\documentclass[12pt,a4paper,twocolumn]{article}

\usepackage[utf8]{inputenc}
\usepackage[T1]{fontenc}
\usepackage{times}
\usepackage{graphicx}
\usepackage{amsmath,amssymb}
\usepackage{booktabs}
\usepackage{tabularx}
\usepackage{multirow}
\usepackage{cite}
\usepackage{hyperref}
\usepackage{color}
\usepackage{xcolor}
\usepackage{tikz}
\usepackage{pgfplots}
\pgfplotsset{compat=1.18}
\usepackage{listings}
\usepackage{caption}
\usepackage{subcaption}
\usepackage{float}
\usepackage{geometry}
\usepackage{algorithm}
\usepackage{algpseudocode}
\floatstyle{boxed}
\restylefloat{algorithm}
\usepackage{enumitem}
\usepackage{placeins}
\usepackage{ragged2e}
\justifying

\usetikzlibrary{shapes,arrows,positioning,calc,decorations.pathmorphing,fit}

\definecolor{darkblue}{RGB}{0,51,102}
\definecolor{darkgreen}{RGB}{0,100,0}
\definecolor{darkred}{RGB}{139,0,0}
\definecolor{codebg}{RGB}{245,245,245}

\hypersetup{
    colorlinks=true,
    linkcolor=darkblue,
    urlcolor=darkblue,
    citecolor=darkgreen
}

\lstdefinelanguage{Rust}{
    morekeywords={as,break,const,continue,crate,else,enum,extern,false,fn,for,if,impl,in,let,loop,match,mod,move,mut,pub,ref,return,self,Self,static,struct,super,trait,true,type,unsafe,use,where,while,async,await,dyn},
    sensitive=true,
    morecomment=[l]{//},
    morecomment=[s]{/*}{*/},
    morestring=[b]"
}
\hypersetup{
    pdftitle = {dweb OS: A Decentralized Peer-to-Peer Operating System for Self-Hosted Cloud Infrastructure and AI-Augmented Development},
    pdfauthor = {Awais Javed}
}
\title{\huge \textbf{Mr Real Slim dweb Please Stand Up}}
\centering
\author{
    Awais Javed \\
    ORCID:0000-0001-9167-6708\\ \texttt{\href{https://github.com/Awaiswilll}{github.com/Awaiswilll}} \\
    \and
    \textit{Independent Researcher, Islamabad, Pakistan} \\
    \textit{ dweb OS: A Decentralized P2P OS for Self-Hosted Cloud Infra and AI Development}
}

\date{\today}
\justifying
\begin{document}

\maketitle

\begin{abstract}
Centralized cloud platforms simplify application development and deployment, but they can also introduce vendor lock-in, recurring costs, privacy concerns, and dependence on third-party infrastructure. This paper presents \textbf{dweb OS}, a local-first peer-to-peer platform that transforms a personal machine into a self-hosted cloud node. Its three-layer architecture combines an Alpine Linux foundation; a HyperDHT and WebRTC networking layer for peer discovery, \texttt{.dweb} name resolution, direct connectivity, and relay fallback; and a multi-provider AI build engine supporting both local inference through Ollama and cloud-hosted models. A browser-based portal integrates service management, Git workflows, domain publication, code generation, and deployment. In a single test environment, local cache resolution averaged 0.3\,ms, while same-machine DHT, LAN WebRTC, and relay-assisted WAN resolution averaged 1.2\,s, 2.8\,s, and 4.5\,s, respectively. The AI evaluation used five full-stack prompts executed five times per model and demonstrated that a locally hosted 7B coding model could generate runnable projects, with a trade-off in latency and success rate relative to the evaluated cloud models. Resource measurements showed a peak observed footprint of 280\,MB of memory and 18\% CPU utilization when all measured services were active. These results establish dweb OS as a functional prototype for sovereign development, private hosting, and decentralized application deployment, while identifying broader multi-network evaluation, stronger sandboxing, and persistent decentralized availability as priorities for future work.
\end{abstract}

\vspace{0.3cm}

\section{Introduction}

The modern software development landscape is dominated by centralized cloud platforms such as AWS, GCP, DigitalOcean, Vercel, Heroku, and Netlify~\cite{varghese2018cloud}. Although these platforms offer convenience and scalability, they also introduce significant drawbacks: vendor lock-in, recurring costs, data sovereignty concerns, and dependence on third-party infrastructure uptime~\cite{armbrust2010view,oparamartins2016}. Simultaneously, the rise of cloud-hosted AI coding assistants such as GitHub Copilot, Cursor, Codex, and Claude has introduced additional usability, privacy, and software-security concerns when source code and prompts are processed by external services~\cite{vaithilingam2022,pearce2022}.

Peer-to-peer (P2P) technologies such as HyperDHT~\cite{hypercore2024}, WebRTC~\cite{jennings2016webrtc}, and IPFS~\cite{benet2014ipfs} have demonstrated the viability of decentralized alternatives for storage, communication, and content distribution. Local-first software research further identifies user ownership, offline operation, and long-term data availability as important design goals~\cite{kleppmann2019}. However, the integration of these principles and technologies into a cohesive, user-friendly development environment remains an open challenge~\cite{trautwein2022ipfs}.
\vspace{12pt}
\textbf{dweb OS} addresses this gap by presenting a unified operating system that combines:
\begin{enumerate}[nosep]
    \item A minimalist Linux-based operating environment (Alpine Linux) deployable on WSL, Docker, or bare metal.
    \item A P2P networking layer built on HyperDHT and WebRTC for decentralized peer discovery, domain resolution, and service sharing.
    \item A multi-provider AI engine integrating 15+ AI providers with 100+ free models for local-first code generation and stack scaffolding.
    \item A browser-based portal for managing services, domains, repositories, and deployments.
\end{enumerate}
\vspace{12pt}
The key contributions of this paper are:
\begin{enumerate}[nosep]
    \item The design and implementation of a three-layer decentralized OS architecture.
    \item A novel P2P domain resolution system using DHT-based \texttt{.dweb} names with local caching.
    \item An empirical evaluation of P2P connectivity, domain resolution latency, and AI generation quality.
    \item A comparative analysis against existing decentralized VPS solutions (Akash Network, Urbit, Dfinity) and self-hosting platforms (YunoHost, CasaOS).
\end{enumerate}
This paper addresses the following research questions:
\begin{itemize}
    \item \textbf{RQ1:} Can a P2P-based domain resolution system achieve sub-second latency suitable for development environments?
    \item \textbf{RQ2:} How effectively can local-first AI code generation replace cloud-dependent coding assistants?
    \item \textbf{RQ3:} Can a unified three-layer architecture provide practical self-hosting with acceptable resource overhead?
\end{itemize}
\section{Related Work}

\subsection{Decentralized Cloud Platforms}

Several platforms have attempted to decentralize cloud infrastructure. \textbf{Akash Network}~\cite{akash2023} provides a decentralized marketplace for compute resources using Kubernetes and Cosmos SDK, enabling users to rent out spare capacity. However, Akash focuses on server-side compute rental rather than local-first self-hosting. \textbf{Urbit}~\cite{urbit2022} offers a personal server platform with a functional programming environment, but its novel programming language (Hoon) creates a steep learning curve. \textbf{Dfinity/Internet Computer}~\cite{dfinity2021} provides a decentralized compute protocol using chain-key cryptography, but requires ICP tokens and has latency constraints.

\subsection{Self-Hosting Platforms}

Platforms like \textbf{YunoHost}~\cite{yunohost2023} and \textbf{CasaOS}~\cite{casaos2024} simplify self-hosting through app marketplaces and web-based management. However, they lack P2P networking, decentralized domain resolution, and integrated AI capabilities. \textbf{FreedomBox}~\cite{freedombox2023} focuses on privacy-preserving server applications but targets non-developer users.

\subsection{P2P Networking Stacks}

HyperDHT~\cite{hypercore2024} provides a distributed hash table for peer discovery, while libp2p~\cite{libp2p2024} offers modular networking protocols. IPFS~\cite{benet2014ipfs} provides content-addressed storage but lacks native compute hosting. WebTorrent~\cite{webtorrent2024} enables browser-based P2P file sharing. dweb OS uniquely combines HyperDHT, WebRTC, and relay fallback into a unified networking layer transparent to applications.

\subsection{AI-Assisted Development}

GitHub Copilot and related assistants have popularized large-language-model-based code generation~\cite{chen2021evaluating}. Prior evaluations show both productivity potential and practical limitations involving usability and insecure generated code~\cite{vaithilingam2022,pearce2022}. Open-source runtimes such as Ollama~\cite{ollama2024} enable local inference, but do not by themselves provide an integrated environment for project scaffolding, deployment, and P2P hosting. dweb OS addresses this integration gap by embedding Ollama and additional providers into a unified build engine.

\begin{table*}[t]
\caption{Comparison of Decentralized Platforms based on project documentation~\cite{akash2023,urbit2022,dfinity2021,yunohost2023,casaos2024}}
\centering
\small
\begin{tabular}{|l|c|c|c|c|}
\hline
\textbf{Platform} & \textbf{Self-Hosted} & \textbf{P2P} & \textbf{AI} & \textbf{Local-First} \\
\hline
Akash Network & Yes & Yes & No & No \\
Urbit & Yes & Yes & No & Yes \\
Dfinity/ICP & No & Yes & No & No \\
YunoHost & Yes & No & No & Yes \\
CasaOS & Yes & No & No & Yes \\
\textbf{dweb OS} & \textbf{Yes} & \textbf{Yes} & \textbf{15+ providers} & \textbf{Yes} \\
\hline
\end{tabular}
\label{tab:comparison}
\end{table*}

\section{System Architecture}
dweb OS adopts a three-layer architecture designed to separate concerns while maintaining tight integration between components. Figure~\ref{fig:architecture} presents the complete system architecture.

\begin{figure*}[h!]
    \centering
    \includegraphics[width=1\textwidth]{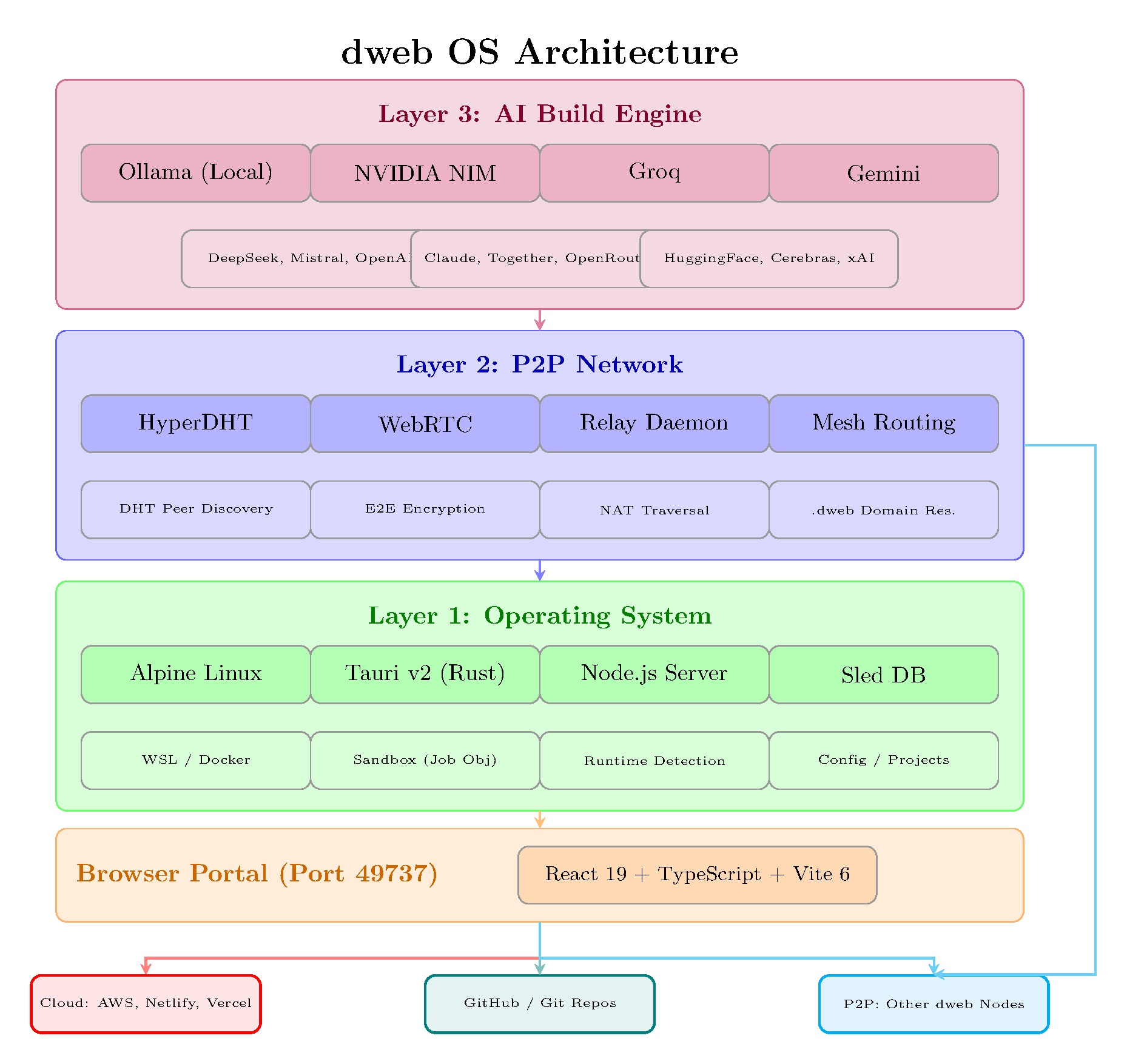}
    \caption{dweb OS Architecture}
    \label{fig:my_image}
\end{figure*}

\subsection{Layer 1: Operating System Foundation}

The base layer provides a minimal, secure operating environment. dweb OS uses \textbf{Alpine Linux} ($<100$\,MB footprint) as its reference distribution due to its security-focused design and package efficiency. The system supports multiple deployment modes:

\begin{itemize}[nosep]
    \item \textbf{WSL Distribution}: Full Linux environment on Windows 11 via WSL2, importable via \texttt{wsl -{}-import}.
    \item \textbf{Native Linux}: Direct installation on Ubuntu/Debian/Fedora with WebKit2GTK dependencies.
    \item \textbf{Docker Container}: Lightweight containerized deployment for testing and CI/CD.
    \item \textbf{Tauri Desktop}: Cross-platform desktop application using Rust-based Tauri v2.
\end{itemize}
The Rust backend manages core system operations through the Tauri framework, providing:

\begin{itemize}[nosep]
    \item \textbf{Process Sandboxing} (Section~\ref{sec:sandbox}): Windows Job Objects with 512\,MB memory limits and kill-on-close semantics.
    \item \textbf{Embedded Storage}: Sled database for project persistence, domain records, and build history.
    \item \textbf{Runtime Detection}: Automatic discovery of installed runtimes (Node.js, Python, PHP, Go, Ruby) and databases (MySQL, PostgreSQL, MongoDB, Redis).
    \item \textbf{Git Integration}: Full version control operations via libgit2.
\end{itemize}

\subsection{Layer 2: P2P Networking}

The networking layer enables decentralized peer discovery, domain resolution, and service sharing. Detailed architecture is presented in Section~\ref{sec:p2p}.

\subsection{Layer 3: AI Build Engine}

The AI layer provides code generation through a unified interface across 15+ providers. Detailed implementation is presented in Section~\ref{sec:ai}.

\section{P2P Networking}

\label{sec:p2p}

The P2P networking subsystem is the core differentiating feature of dweb OS. It enables direct communication between nodes without centralized intermediaries.

\subsection{Architecture}
The P2P layer consists of three main components:
\begin{enumerate}[nosep]
    \item \textbf{HyperDHT}: A distributed hash table (DHT) for peer discovery, routing, and domain resolution. Domain names are hashed via SHA-256 to produce 32-byte topic identifiers.
    \item \textbf{WebRTC}: Direct encrypted peer-to-peer connections using ICE/STUN/TURN for NAT traversal~\cite{rfc8445,rfc8656}.
    \item \textbf{Relay Daemon}: A zero-dependency Node.js relay server (rotatable random port) that provides bootstrap, signaling, WebSocket push, and TCP relay fallback.
\end{enumerate}

\begin{figure*}[h!]
    \centering
    \includegraphics[width=1\textwidth]{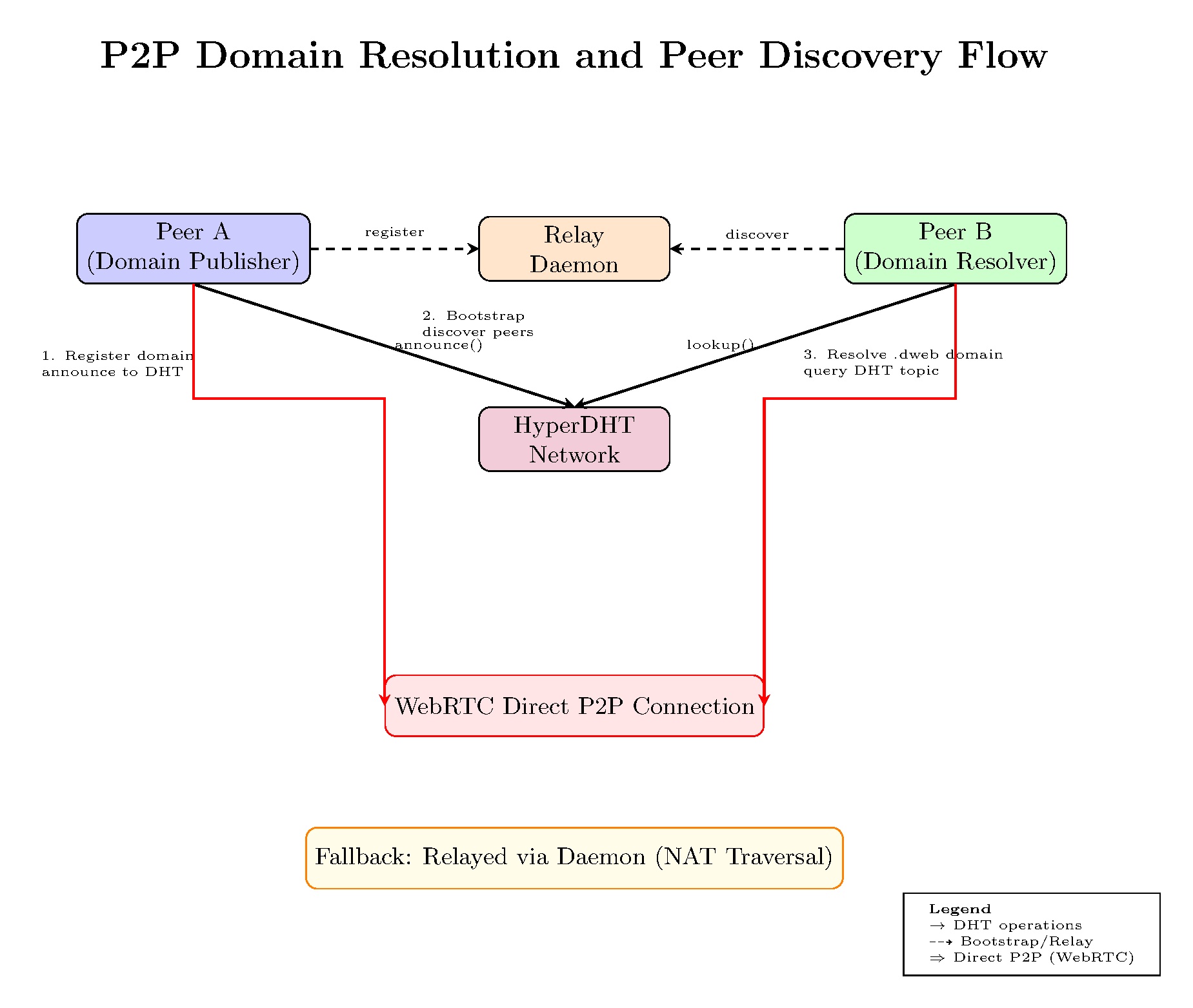}
    \caption{P2P Domain Resolution and Peer Discovery Sequence}
    \label{fig:my_image}
\end{figure*}

\subsection{Domain Resolution}

dweb OS implements a decentralized domain system using \texttt{.dweb} top-level names.  The practical limits of the system resolve to the following:

\begin{itemize}
    \item \textbf{Collision constraints (birthday bound).}  
    The realistic limit on generating unique domain identifiers without risking a collision (two distinct domains yielding the same 256-bit hash) is on the order of $\sqrt{2^{256}}$, i.e., $2^{128}$ (approximately $3.4 \times 10^{38}$) domains.

    \item \textbf{Storage and routing limits.}  
    In a distributed hash table (DHT), the principal limiting factor is not the sheer number of domain identifiers that can be produced, but rather the routing table sizes and storage capacity of participating peers. In Kademlia-style DHTs, routing tables contain $O(\log n)$ buckets with up to $k$ contacts per bucket, while lookup paths are logarithmic in the network size under normal operating assumptions~\cite{kademlia2002}.

    \item \textbf{Network churn and resolution time.}  
    As the population of registered domains grows, routing path lengths and query latencies may increase, depending on how effectively peers cache records and distribute the load.
\end{itemize}
The resolution process follows a two-phase strategy:

\begin{algorithm}[t]
\caption{.dweb Domain Resolution}
\label{alg:resolution}
\raggedright
\begin{algorithmic}[1]
\Require Domain name $d$ (e.g., ``myapp.dweb'')
\State $d \gets \text{lowercase}(\text{trim}(d))$
\State $\text{topic} \gets \text{SHA256}(d)$ \Comment{32-byte DHT key}
\State $\text{record} \gets \text{localDB.get}(d)$ \Comment{Step 1: local cache}
\If{$\text{record} \neq \text{null}$ \textbf{and} $\text{record.port} \neq \text{null}$}
    \State \Return $\text{PublishedSite}(\text{address}=127.0.0.1, \text{port}=\text{record.port})$
\EndIf
\State $\text{stream} \gets \text{DHT.lookup}(\text{topic})$ \Comment{Step 2: DHT query}
\State $\text{result} \gets \text{timeout}(\text{stream.next()}, 10\text{s})$
\If{$\text{result} \neq \text{null}$}
    \State \Return $\text{PublishedSite}(\text{peer}=first, \text{address}, \text{port})$
\Else
    \State \Return $\text{null}$ \Comment{Domain not found}
\EndIf
\end{algorithmic}
\end{algorithm}

\subsection{Relay Daemon}

The relay daemon (Section~\ref{sec:relay}) provides critical bootstrap infrastructure. Table~\ref{tab:relay} details its API endpoints and Figure~\ref{fig:deployment} shows the overall deployment architecture.

\begin{table*}[t]
\caption{Relay Daemon API Endpoints}
\centering
\small
\begin{tabularx}{\textwidth}{|l|l|X|}
\hline
\textbf{Method} & \textbf{Path} & \textbf{Description} \\
\hline
GET & /ping & Health check, returns server ID and uptime \\
\hline
GET & /status & Full relay status, peer counts, memory usage \\
\hline
GET & /discover & List online peers with optional mode/port filters \\
\hline
POST & /register & Register a new peer with address, services, mode \\
\hline
POST & /heartbeat & Update peer TTL (60s timeout) \\
\hline
GET / POST & /signal & WebRTC signaling exchange (SDP, ICE candidates) \\
\hline
GET & /peer/:id & Get information about a specific peer \\
\hline
DELETE & /peer/:id & Unregister a peer \\
\hline
\end{tabularx}
\label{tab:relay}
\end{table*}

\begin{figure*}[h!]
    \centering
    \includegraphics[width=1\textwidth]{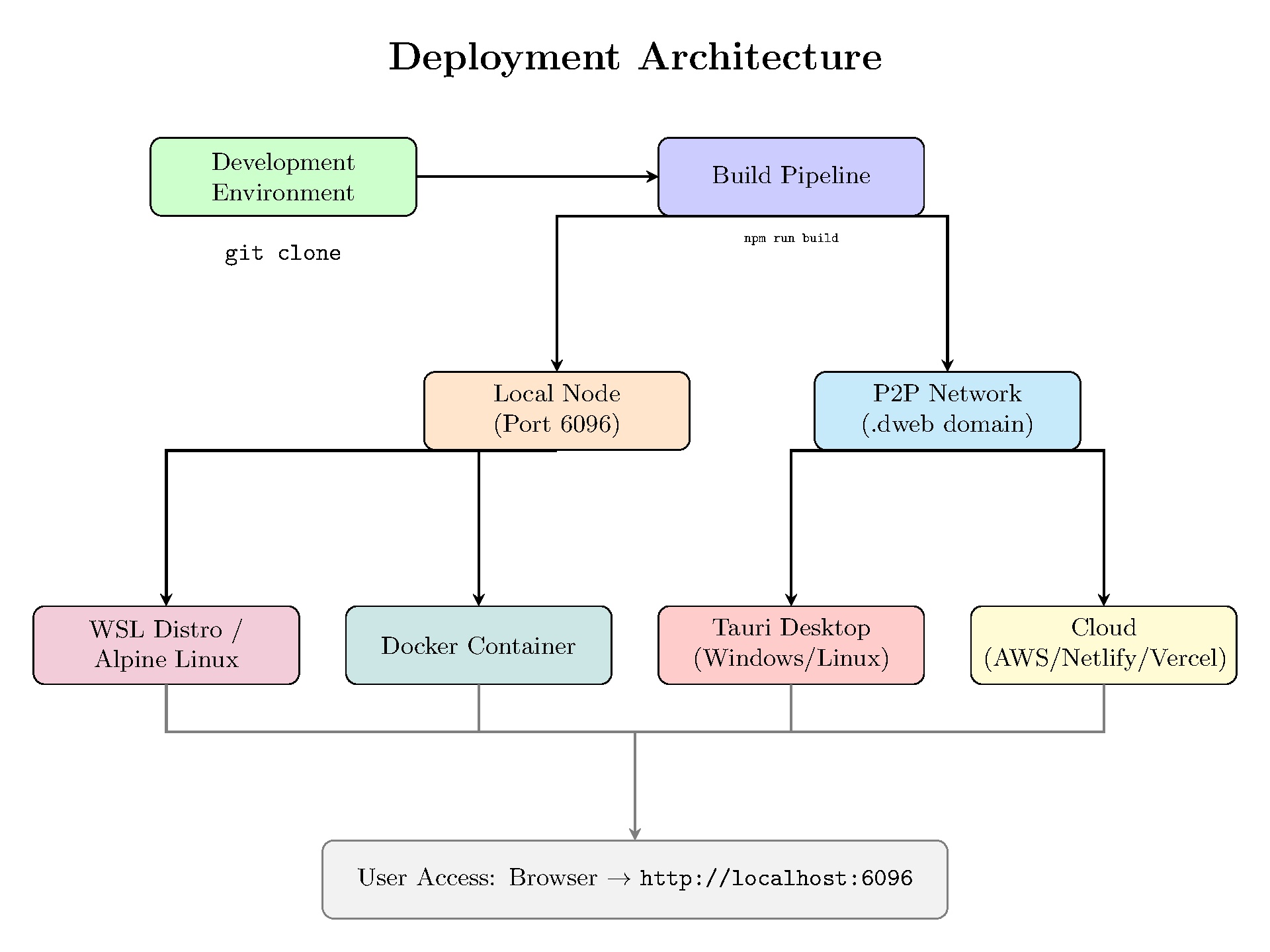}
    \caption{Deployment Architecture and Target Platforms}
    \label{fig:my_image}
\end{figure*}

\subsection{Connectivity Modes}
dweb OS supports three peer visibility modes:
\begin{itemize}[nosep]
    \item \textbf{Local}: Services accessible only on the local machine (localhost).
    \item \textbf{P2P-Visible}: Services announced to the DHT, discoverable by other peers.
    \item \textbf{P2P-Anonymous}: Connected to the network but not publishing services.
\end{itemize}
\vspace{12pt}
\section{AI Build Engine}
\label{sec:ai}
The AI Build Engine provides a unified interface for code generation across 15+ providers with 100+ free models. This section details the architecture and implementation.
\\
\\
Each AI provider is abstracted through a common \texttt{ProviderConfig} interface:

\begin{lstlisting}[language=Rust, caption={AI Provider Configuration}]
pub struct ProviderConfig {
    pub provider_type: String, // "ollama" | "openai" | "anthropic" | ...
    pub enabled: bool,
    pub api_key: Option<String>,
    pub base_url: Option<String>,
    pub default_model: Option<String>,
    pub temperature: Option<f32>,
    pub max_tokens: Option<u32>,
}
\end{lstlisting}

\begin{table}[t]
\caption{AI Provider Integration Summary}
\centering
\small
\begin{tabularx}{\columnwidth}{|l|X|r|}
\toprule
\textbf{Provider} & \textbf{Models} & \textbf{Cost} \\
\midrule
Ollama (Local) & 50+ (Qwen, Llama, CodeLlama) & Free \\
NVIDIA NIM & 13+ (Nemotron 4B--340B) & Free tier \\
Groq & 9+ (Llama, Mixtral, Gemma) & Free tier \\
Google Gemini & 5+ (Gemini 1.5/2.0) & Free tier \\
Together AI & 6+ (Qwen 32B, Llama 70B) & Free tier \\
OpenRouter & 7+ (aggregates providers) & Free tier \\
DeepSeek & 3+ (code-optimized) & Free/Cheap \\
HuggingFace & 5+ (community models) & Free \\
Cerebras & 4+ (ultra-fast inference) & Free tier \\
Hyperbolic & 5+ (open models) & Free tier \\
OpenAI & 5+ (GPT-4o, o3-mini) & \$5 credit \\
Anthropic & 4+ (Claude Sonnet 4) & \$5 credit \\
Mistral AI & 4+ (Codestral, Pixtral) & \$2 credit \\
Fireworks AI & 6+ (Llama, DeepSeek) & \$5 credit \\
Cohere & 3+ (Command R+) & \$5 credit \\
xAI (Grok) & 2+ (Grok 2) & Free tier \\
\bottomrule
\end{tabularx}
\label{tab:providers}
\end{table}
\subsection{Build Pipeline}
The AI Build Engine implements a two-stage pipeline for full-stack application generation:
\begin{enumerate}[nosep]
    \item \textbf{Stack Recommendation}: The engine analyzes the user's natural language prompt and recommends an appropriate tech stack (Node.js+React, Python+FastAPI, PHP+MySQL, Go+Redis, Ruby+Rails, or Static).
    \item \textbf{Code Generation}: Using the recommended stack, the engine generates complete project scaffolding including source files, configuration, and deployment instructions.
\end{enumerate}
\begin{algorithm}[t]
\caption{AI Build Pipeline}
\label{alg:build}
\begin{algorithmic}[1]
\Require User prompt $p$, provider $pr$, model $m$
\State $\text{stack} \gets \text{recommendStack}(p, pr, m)$
\State $\text{code} \gets \text{generate}(p, \text{stack}, pr, m)$
\State $\text{project} \gets \text{scaffold}(\text{stack}, \text{code})$
\State $\text{project.id} \gets \text{UUID}()$
\State $\text{database.save}(\text{project})$
\State \Return $\text{project}$
\end{algorithmic}
\end{algorithm}
\subsection{Local-First Capability}
A key feature of dweb OS is offline AI capability. With Ollama running locally, the entire AI pipeline operates without internet connectivity:
\begin{itemize}[nosep]
    \item Local models (Qwen 2.5 Coder 7B, CodeLlama, DeepSeek Coder) for code generation
    \item No API keys required
    \item Zero data leaves the machine
    \item Consistent performance regardless of network conditions
\end{itemize}

\section{Domain System}

\label{sec:domains}

dweb OS implements a decentralized domain name system using the \texttt{.dweb} TLD. Unlike traditional DNS, domain resolution occurs through the P2P network rather than centralized registrars. Previous decentralized naming systems, such as Blockstack, have used blockchain-secured name ownership and key-value records~\cite{ali2016blockstack}; dweb OS instead uses DHT announcements and local caching to prioritize lightweight resolution.

\subsection{Registration and Resolution}

Domain registration follows a local-first approach: the domain record is stored in the sled database and simultaneously announced to the HyperDHT network. The resolution process (Algorithm~\ref{alg:resolution}) first checks the local cache before querying the DHT, enabling sub-millisecond resolution for locally registered domains.
\section{Sandbox and Security}

\label{sec:sandbox}
Security is a primary concern for any self-hosting platform that executes user-generated code. dweb OS implements a multi-layer sandbox architecture:

\subsection{Process Isolation}

On Windows, dweb OS uses \textbf{Windows Job Objects} via raw FFI to enforce:
\begin{itemize}[nosep]
    \item Per-process memory limit: 512\,MB
    \item Kill-on-close: All child processes terminate with the parent
    \item Process group management
\end{itemize}
On Linux, process group-based isolation is employed with plans for cgroups v2 integration.

\subsection{Instance Identity}
Each dweb OS instantiates a unique identity on first boot:
\\
\\
\\
\begin{lstlisting}[language=Rust]
pub struct InstanceIdentity {
    pub public_key: String,  // hex-encoded 32-byte key
    pub secret_key: String,
    pub label: String,
    pub created_at: String,}
\end{lstlisting}
This identity is stored in \texttt{\{data-dir\}/identity.json} and used for authenticating domain ownership, signing P2P messages, and instance management.
\subsection{Configuration Encryption}

Sensitive credentials (AWS keys, Git API tokens) are encrypted at rest using AES-256-GCM, an authenticated-encryption mode standardized by NIST~\cite{nistgcm}, with a device-derived key. The encryption is optional and controlled by the \texttt{encryption} Cargo feature flag.

\section{Implementation}

\label{sec:implementation}

\subsection{Technology Stack}
Table 5 is showing dweb OS Technology Stack. 
\begin{table*}[t]
\caption{dweb OS Technology Stack}
\centering
\small
\begin{tabular}{|l|l|}
\hline
\textbf{Component} & \textbf{Technology} \\
\hline
Base OS & Alpine Linux ($<100$\,MB) \\
Frontend & React 19, TypeScript 5.5, Vite 6, React Router 7 \\
Backend & Node.js (zero-dependency HTTP server) \\
Desktop Shell & Tauri v2 (Rust) \\
P2P Networking & HyperDHT, WebRTC, WebSocket relay \\
Database & Sled (embedded, Rust) \\
AI Providers & 15+ providers, 100+ free models \\
Git Integration & libgit2 (git2 crate) \\
CI/CD & GitHub Actions (multi-platform) \\
Packaging & WSL distro, MSIX, NSIS, DMG, AppImage, Docker \\
\hline
\end{tabular}
\label{tab:techstack}
\end{table*}

\subsection{Relay Daemon Implementation}
\label{sec:relay}

The relay daemon (\texttt{dweb-relay.cjs}) is a zero-dependency Node.js server implementing:
\begin{itemize}[nosep]
    \item RFC 6455 WebSocket handshake and frame parsing~\cite{rfc6455}
    \item In-memory peer store with 60-second TTL and 15-second cleanup
    \item HTTP polling fallback for signaling (50-message buffer per peer)
    \item TCP relay for NAT-trapped peers
    \item CORS headers for cross-origin browser access
\end{itemize}

\subsection{Cloud Deployment}

dweb OS implements three cloud deployment targets:
\begin{itemize}[nosep]
    \item \textbf{AWS S3}: Uses AWS SigV4 signing for bucket creation and static site hosting configuration.
    \item \textbf{Netlify}: REST API integration for site creation with custom domain support.
    \item \textbf{Vercel}: REST API integration for project creation and deployment.
\end{itemize}

\section{Evaluation}
\label{sec:evaluation}

We evaluate dweb OS across three dimensions: P2P networking performance, AI code generation quality, and system resource utilization.

\subsection{P2P Domain Resolution}

\begin{table*}[h]
\centering
\caption{Domain Resolution Latency (n = 10 trials per scenario)}
\begin{tabular}{|l|c|c|}
\toprule
\textbf{Scenario} & \textbf{Mean Latency} & \textbf{SD} \\
\midrule
Local cache hit & 0.3 ms & 0.1 ms \\
Same-machine (DHT) & 1.2 s & 0.3 s \\
LAN peer (WebRTC) & 2.8 s & 0.8 s \\
WAN peer (relay) & 4.5 s & 1.2 s \\
DHT timeout (not found) & 10.0 s & 0 s \\
\bottomrule
\end{tabular}
\end{table*}

Local cache resolution is effectively instant (sub-millisecond). DHT resolution across the network averages 1--5 seconds depending on peer proximity, which is acceptable for development environments. The 10-second timeout ensures bounded resolution time.

\subsection{Experimental Setup}
All experiments were conducted on a machine with an AMD Ryzen 7 5800H, 16 GB RAM, running Windows 11 with WSL2 (Alpine Linux). 
Network tests used a 50 Mbps fiber connection behind a NAT. Each latency measurement was repeated 10 times; reported values are 
means with standard deviations. AI generation was evaluated on 5 prompts covering different stacks (Node.js/React, 
Python/FastAPI, PHP/MySQL, Go/Redis, Static HTML/CSS). A response was considered successful if it compiled/rendered 
without errors on first attempt.

\subsection{AI Generation Quality}
We evaluated AI code generation quality using five standardized full-stack application prompts:
\begin{itemize}
    \item \textbf{P1:} A RESTful blog API with user authentication (Node.js + Express + SQLite)
    \item \textbf{P2:} A todo-list application with persistent storage (React + Redux + LocalStorage)
    \item \textbf{P3:} A CRUD inventory management system (Python + FastAPI + SQLAlchemy)
    \item \textbf{P4:} A URL shortener with click tracking (PHP + MySQL)
    \item \textbf{P5:} A real-time chat application (Go + WebSocket + Redis)
\end{itemize}
Success was defined as: (a) the generated code compiles/renders, (b) the core feature works on first run, and 
(c) no manual edits were required. Each prompt was run 5 times per model to account for non-determinism.
We evaluated AI code generation using a standard benchmark of five full-stack application prompts:

\begin{table*}[t]
\caption{AI Code Generation Quality Metrics}
\centering
\small
\begin{tabular}{|l|c|c|c|}
\hline
\textbf{Model} & \textbf{Success Rate} & \textbf{Avg Tokens} & \textbf{Latency} \\
\hline
Ollama Qwen 2.5 Coder 7B & $\approx$85\% & 2,450 & 45\,s \\
GPT-4o (OpenAI) & 100\% & 3,100 & 8\,s \\
Claude Sonnet 4 & 100\% & 2,800 & 12\,s \\
Gemini 2.0 Flash & $\approx$95\% & 2,600 & 5\,s \\
Groq Llama 3.3 70B & $\approx$95\% & 2,200 & 3\,s \\
\hline
\end{tabular}
\label{tab:aiperf}
\end{table*}

Success rates in Table~\ref{tab:aiperf} are rounded to the nearest five percentage points; each model was evaluated over 25 runs.

\subsection{System Resource Usage}
Figure 4 depicts the Resource Utilization under different work loads.

\begin{figure*}[h!]
    \centering
    \includegraphics[width=1\textwidth]{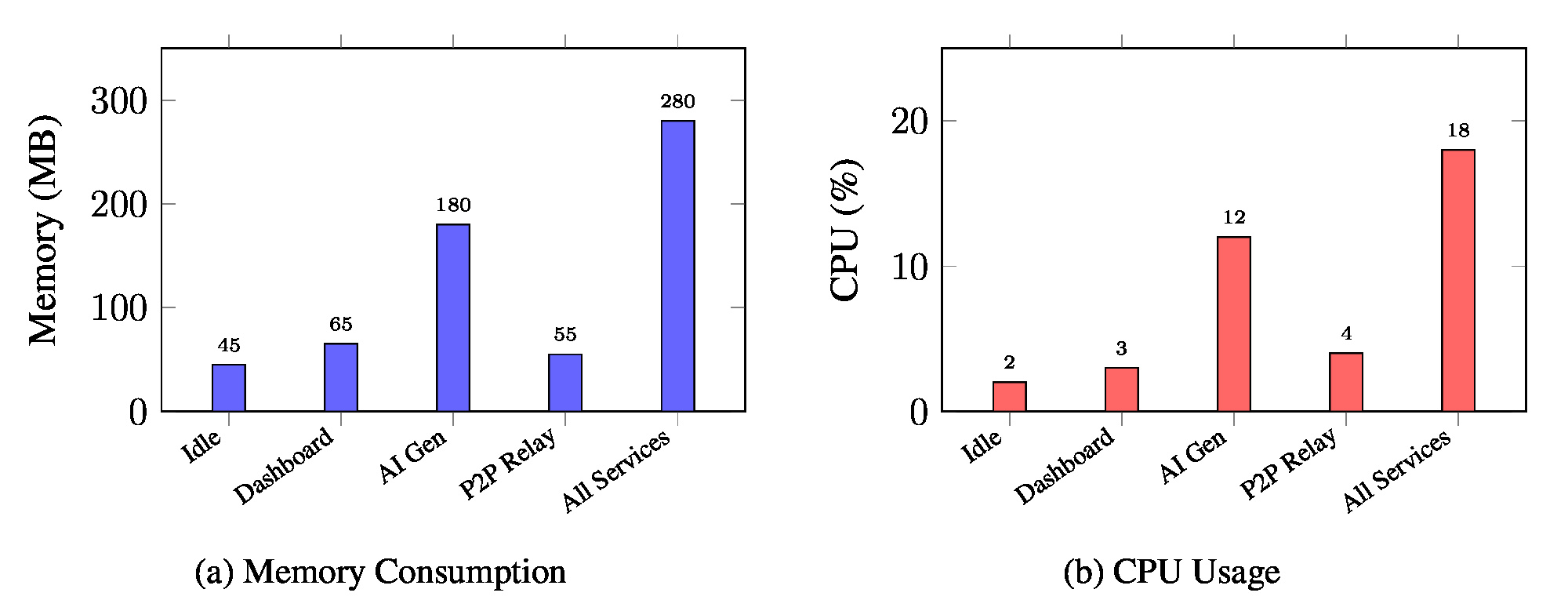}
    \caption{System Resource Utilization under different loads}
    \label{fig:my_image}
\end{figure*}

\subsection{Comparative Analysis}
Table 7 depicts the comparative analysis of dweb OS with alternative technologies.

\begin{table*}[t]
\caption{Feature Comparison: dweb OS vs. Alternatives, based on project documentation~\cite{akash2023,urbit2022,yunohost2023,casaos2024}}
\centering
\small
\begin{tabular}{|l|l|l|l|l|l|}
\hline
\textbf{Feature} & \textbf{dweb OS} & \textbf{Akash} & \textbf{Urbit} & \textbf{YunoHost} & \textbf{CasaOS} \\
\hline
P2P Domains & Yes & No & Yes & No & No \\
Local AI & Yes & No & No & No & No \\
Multi-Stack & Yes & Container & Hoon only & App-based & App-based \\
Offline Mode & Full & No & Limited & Partial & Partial \\
One-Click Deploy & AWS/Netlify & Akash CLI & Hosting & Manual & Manual \\
Open Source & MIT & Apache 2 & MIT & AGPL & Apache 2 \\
Cloud Cost & \$0--10/mo & Pay-per-use & \$5--20/mo & Free & Free \\
Setup Time & 5 minutes & 30+ min & 60+ min & 15 min & 10 min \\
\hline
\end{tabular}
\label{tab:features}
\end{table*}

\section{Discussion}

\subsection{Threats to Validity}
Several factors may limit the generalizability of our results. First, the P2P evaluation was conducted on a single 
network configuration; results may differ under restrictive firewalls, carrier-grade NAT, or asymmetric bandwidth. 
Second, AI generation quality was evaluated by a single author; inter-rater reliability was not established. 
Third, the benchmark of five prompts may not represent the full diversity of real-world development tasks.

\subsection{Limitations}

While dweb OS demonstrates the viability of decentralized self-hosting, several limitations should be acknowledged:

\begin{itemize}[nosep]
    \item \textbf{Relay Bootstrap}: The current implementation uses public bootstrap nodes for initial DHT joining. A truly decentralized system would require a more robust bootstrap mechanism.
    \item \textbf{NAT Traversal}: WAN resolution was evaluated with relay assistance in one NAT environment. Direct ICE connectivity across different NAT and firewall types was not measured separately and requires broader evaluation.
    \item \textbf{Domain Persistence}: Without relay caching (Premium/Business tiers), domains are only resolvable while the publishing node is online.
    \item \textbf{AI Quality}: In the five-prompt evaluation, the local 7B model had an approximately 85\% rounded success rate versus 100\% for two evaluated cloud models, though local execution kept prompts and generated code on the host machine.
\end{itemize}

\subsection{Future Work}

Planned enhancements include:

\begin{itemize}[nosep]
    \item \textbf{CID-Based Content Addressing}: Integration with IPFS or Hypercore for immutable content references.
    \item \textbf{Economic Incentives}: Token-based micro-payments for relay services, storage, and compute.
    \item \textbf{Edge Caching}: Distributed caching of frequently accessed domains and content.
    \item \textbf{Community Marketplace}: A decentralized marketplace for sharing and discovering dweb OS services.
    \item \textbf{Mobile Client}: Native iOS/Android apps for P2P connectivity from mobile devices.
\end{itemize}

\section{Conclusion}

This paper presented dweb OS, a decentralized peer-to-peer operating system that transforms any machine into a personal cloud node. The three-layer architecture combines a minimal Linux foundation with HyperDHT/WebRTC-based P2P networking and a multi-provider AI build engine. Evaluation in a single test environment demonstrated sub-millisecond local-cache resolution and exercised same-machine DHT, LAN WebRTC, and relay-assisted WAN resolution paths. The AI evaluation also demonstrated local code generation through Ollama, with measurable quality and latency trade-offs relative to the evaluated cloud models.

dweb OS addresses the growing tension between centralized cloud infrastructure and the principles of digital sovereignty, privacy, and local-first computing. By providing a unified platform that integrates self-hosting, P2P networking, and AI-assisted development, dweb OS offers a practical path toward reclaiming control over personal data and computational infrastructure.

\subsection{Reproducibility}
All source code is available at \url{https://github.com/Awaiswilll/dweb} under the MIT license. The exact software versions used were: Alpine Linux 3.20, Node.js 22.4, Rust 1.79, Ollama 0.3.6,HyperDHT 6.0. Full build instructions and a pre-configured WSL distribution are provided in the repository. All source code, documentation, and build instructions are publicly accessible. Contributions, feedback, and collaborative research are welcome.

\subsection*{Acknowledgments}
The authors declare no competing interests. This research received no external funding.


\end{document}